\documentclass[aps,prl,reprint,floatfix,amsmath,amssymb,superscriptaddress]{revtex4-2}

\usepackage{graphicx}
\usepackage{hyperref}
\usepackage{amsmath,amssymb}

\newcommand{\secpar}[1]{\par\textbf{\textit{#1.}}---\ignorespaces}
\begin{document}

\title{Breaking symmetry to cool beyond symmetry limits}
\author{Congyu Xu}
\affiliation{Department of Physics, State Key Laboratory of Quantum Functional Materials, and Guangdong Basic Research Center of Excellence for Quantum Science, Southern University of Science and Technology, Shenzhen 518055, China}
\author{Keyi Huang}
\affiliation{Department of Physics, State Key Laboratory of Quantum Functional Materials, and Guangdong Basic Research Center of Excellence for Quantum Science, Southern University of Science and Technology, Shenzhen 518055, China}
\author{Xuanran Zhu}
\affiliation{Department of Physics, State Key Laboratory of Quantum Functional Materials, and Guangdong Basic Research Center of Excellence for Quantum Science, Southern University of Science and Technology, Shenzhen 518055, China}
\author{Yu-ang Fan}
\affiliation{Department of Physics, State Key Laboratory of Quantum Functional Materials, and Guangdong Basic Research Center of Excellence for Quantum Science, Southern University of Science and Technology, Shenzhen 518055, China}
\author{Hongfeng~Liu}
\affiliation{Department of Physics, State Key Laboratory of Quantum Functional Materials, and Guangdong Basic Research Center of Excellence for Quantum Science, Southern University of Science and Technology, Shenzhen 518055, China}
\author{Xinyue Long}
\affiliation{Quantum Science Center of Guangdong-HongKong-Macao Greater Bay Area, Shenzhen 518045, China}
\author{Xinfang Nie}
\email[Corresponding author: ]{niexinfang@quantumsc.cn}
\affiliation{Quantum Science Center of Guangdong-HongKong-Macao Greater Bay Area, Shenzhen 518045, China}
\author{Dawei Lu}
\email[Corresponding author: ]{ludw@sustech.edu.cn}
\affiliation{Department of Physics, State Key Laboratory of Quantum Functional Materials, and Guangdong Basic Research Center of Excellence for Quantum Science, Southern University of Science and Technology, Shenzhen 518055, China}
\affiliation{Quantum Science Center of Guangdong-HongKong-Macao Greater Bay Area, Shenzhen 518045, China}
\date{\today}

\begin{abstract}
Quantum cooling is limited not only by how efficiently entropy is
removed but also by symmetry. Symmetric entropy extraction keeps a
state maximally mixed within each symmetry sector and freezes the sector
weights, setting tight, protocol-independent purity bounds. Exceeding them requires a resource that splits exactly into
asymmetry and redistribution of sector weights; we find its minimum for
cooling to a pure state. Experiments on a spin quantum processor confirm
that symmetry breaking cools beyond these bounds, informing algorithmic
cooling and qubit initialization in quantum computers.
\end{abstract}

\maketitle

\secpar{Introduction}Preparing quantum systems in low-entropy states is a prerequisite for
quantum technologies. Quantum computers require nearly pure qubits and
fresh ancillas during computation \cite{Boykin2002,Oftelie2024}.
Quantum simulators likewise need controlled initialization near the
states to be explored \cite{Raghunandan2020}. In magnetic resonance,
spin hyperpolarization enhances otherwise weak signals \cite{Eills2023}.
High-polarization initialization has also been demonstrated for nuclear-spin
registers coupled to nitrogen-vacancy centers in diamond \cite{Xu2019}.
In all of these settings, cooling---here meaning lowering the entropy and raising the purity
of a register---sets the quality of
every operation that follows.

A widely used strategy is to transfer entropy to auxiliary qubits that
are subsequently reset, as in heat-bath algorithmic cooling
\cite{Boykin2002,Park2016}, demonstrated with nuclear spins over
repeated rounds \cite{Baugh2005,Ryan2008}. Dynamic protocols address
cooling on contemporary quantum processors \cite{Oftelie2024}, and
self-contained refrigeration has been realized with three nuclear spins
\cite{Huang2024}. Quantum state structure can also change thermodynamic
performance: correlations and coherence can reverse heat flow between
spins \cite{Micadei2019,Huang2026}, and steering underlies
work-extraction advantages of a spin heat engine \cite{Ji2022}. These
approaches face two kinds of limits. The achievable polarization of
reset-based cooling is bounded \cite{Schulman2005,Raeisi2015,Rodriguez2016},
and in many platforms the cooling interaction is symmetric: identical
spins couple equally to a common probe, ancilla, or central spin
\cite{Rao2020,Dasari2022}. Such symmetries produce conserved quantities
in open-system dynamics \cite{Buca2012,Albert2014} and dark states in
central-spin models \cite{Villazon2020}.
Strikingly, a system coupled symmetrically to a bath at absolute zero,
the coldest possible environment, can remain mixed however long it is
cooled.
Breaking symmetry, for instance by alternating noncommuting
system--ancilla couplings, can let interacting spin networks approach a
pure state \cite{Sur2026}; this shows that symmetry breaking helps, but
not how far symmetric cooling can go or how much symmetry breaking a
given target requires. What has been missing is a general answer,
independent of the particular protocol, to two questions: how cold can
a system become when the cooling dynamics respects a symmetry, and what
exactly must be supplied to go further?

\begin{figure}[tbp]
\centering
\includegraphics[width=\columnwidth]{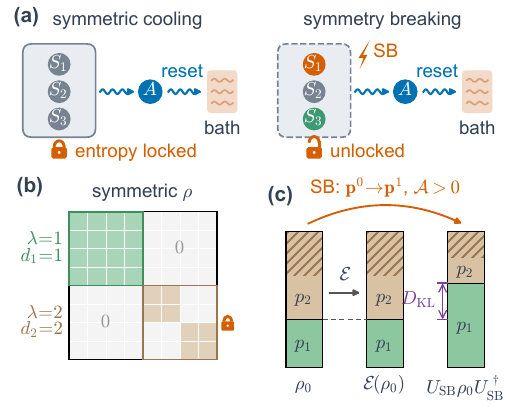}
\caption{Symmetry limits on cooling and the resource needed to exceed
them, illustrated for three qubits with permutation symmetry $S_3$.
(a) Physical picture: identical targets cannot release part of their
entropy (lock) to the ancilla $A$, which is reset to a bath;
symmetry-breaking (SB) control makes them distinguishable and releases
it.
(b) Density matrix of a symmetric state (schematic), with the basis
states grouped by sector. Colored cells are nonzero; coherences between
sectors vanish (gray, 0). The $\lambda=1$ block (green, $d_1=1$) can hold an
arbitrary state, whereas the $\lambda=2$ block (brown, $d_2=2$) consists
of two identical copies, i.e., a maximally mixed factor $I_2/2$ (lock)
that no symmetric operation can purify.
(c) Sector populations (schematic). Hatching marks the locked part of
the $\lambda=2$ population. Extraction $\mathcal E$ conserves the
populations (dashed line), so the locked part persists; SB control
generates asymmetry $\mathcal A$, changes $\mathbf p^0\to\mathbf p^1$, and shrinks
the locked part.}
\label{fig:symmetry_resource}
\end{figure}

Here we answer both questions. A symmetry restricts cooling in two
distinct ways. Within each symmetry sector, a symmetric state cannot
single out any direction in the subspace on which the symmetry acts, so
it must stay maximally mixed there; and symmetric extraction cannot move
population from one sector to another. Together these fix tight bounds
on the purity and entropy that depend only on the initial sector
weights, not on how strongly or how often entropy is extracted
(Fig.~\ref{fig:symmetry_resource}). Going beyond them requires a
resource that splits exactly into two parts: asymmetry, familiar from the
resource theory of reference frames \cite{Bartlett2007,Marvian2014}, and
a classical redistribution of the sector weights. The redistribution is itself a product of symmetry breaking, since
symmetric control cannot move population between sectors, yet the
asymmetry does not register it. It moves the bounds themselves and
survives after the asymmetry has decayed, so a brief symmetry-breaking
step can leave a lasting cooling advantage. We
also derive the resource needed to reach a target purity and its exact
minimum for cooling to a pure state. Finally, we test these predictions
on a three-spin register with permutation symmetry in a nuclear magnetic
resonance (NMR) experiment: symmetry-breaking control cools beyond the
symmetry limit, whereas symmetry-preserving control does not.

\secpar{Symmetry limits on cooling}Consider a system whose cooling dynamics respects a symmetry group $G$,
finite or compact. The symmetry divides the Hilbert space into sectors
$\lambda$. Each sector consists of a $d_\lambda$-dimensional part on
which the symmetry acts, an irreducible representation, and a remaining
part that the symmetry does not see (details in the Supplemental
Material). We denote by $p_\lambda$ the population of sector $\lambda$
and by $\mathbf p=\{p_\lambda\}$ the population vector. A state that
respects the symmetry has no coherence between sectors; within each
sector it cannot prefer any direction of the symmetry-acted part, so it
is maximally mixed there, and only the remaining part can carry an
arbitrary state $\tau_\lambda$ [Fig.~\ref{fig:symmetry_resource}(b)].
Symmetric extraction can purify the $\tau_\lambda$ but cannot move
population between sectors. This yields
\begin{equation}
\begin{aligned}
\mathcal P(\rho)
&\le
\mathcal P_{\max}^{\mathrm{sym}}(\mathbf p)
=\sum_{\lambda}\frac{p_{\lambda}^{2}}{d_{\lambda}},
\\
S(\rho)
&\ge
S_{\min}^{\mathrm{sym}}(\mathbf p)
=H(\mathbf p)+\sum_{\lambda}p_{\lambda}\ln d_{\lambda},
\end{aligned}
\label{eq:symmetry_bounds}
\end{equation}
for the purity $\mathcal P(\rho)=\operatorname{Tr}(\rho^2)$ and the von
Neumann entropy $S(\rho)=-\operatorname{Tr}(\rho\ln\rho)$, where
$H(\mathbf p)=-\sum_{\lambda}p_{\lambda}\ln p_{\lambda}$ is the Shannon
entropy of the sector populations. Both bounds are tight: they are
reached when every occupied $\tau_\lambda$ is pure. They depend only on
the populations, so for any extraction that respects the symmetry and
conserves the populations, the initial $\mathbf p^0$ fixes them,
however strongly or often extraction is applied.

To quantify how far a state departs from the symmetry, we compare it
with its symmetrized version $\mathcal T_G(\rho)$, the average of $\rho$
over all symmetry operations (for three qubits, over the six
permutations); this average keeps the sector populations. The relative
entropy of asymmetry,
$\mathcal A(\rho)=S[\mathcal T_G(\rho)]-S(\rho)$, is the standard measure of
this departure in the resource theory of asymmetry
\cite{Bartlett2007,Marvian2014,Marvian2016}. It does not register,
however, whether the populations have moved away from their initial
values. We therefore measure the distance to the set
$\mathcal F_{\mathbf p^0}$ of symmetric states with the initial
populations, and call it the structural cooling resource,
\begin{equation}
R_{\mathbf p^0}(\rho)
=\min_{\sigma\in\mathcal F_{\mathbf p^0}}
D(\rho\Vert\sigma)
=\mathcal A(\rho)
+D_{\mathrm{KL}}\!\left(
\mathbf p(\rho)\Vert\mathbf p^0
\right),
\label{eq:purification_resource}
\end{equation}
where $D$ is the quantum relative entropy and
$D_{\mathrm{KL}}(\mathbf p\Vert\mathbf p^0)
=\sum_{\lambda}p_{\lambda}\ln(p_{\lambda}/p_{\lambda}^0)$ its classical
counterpart; logarithms are natural, so entropies and resources are in
nats. The exact split (proved in the Supplemental Material) separates
two physically different departures: $\mathcal A$ measures broken symmetry, and
$D_{\mathrm{KL}}$ measures population moved between sectors, even when
the state is again symmetric.

An operation that respects the symmetry and conserves every sector
population keeps $\mathcal F_{\mathbf p^0}$ in place, so by the
data-processing inequality it cannot increase $R_{\mathbf p^0}$. A
symmetric initial state therefore keeps $R_{\mathbf p^0}=0$, and
exceeding either initial bound requires $R_{\mathbf p^0}>0$; this is
necessary, though not sufficient. With unitary controls, the resource
can only come from breaking the symmetry, because a symmetric unitary
preserves both the symmetry and the populations.

The role of asymmetry is quantitative. Symmetrizing a state lowers its
purity by at most $\mathcal A$, by the quantum Pinsker inequality, and lowers its
entropy by exactly $\mathcal A$ (Supplemental Material). Applying
Eq.~\eqref{eq:symmetry_bounds} to the symmetrized state then gives, for
any state,
\begin{equation}
\begin{aligned}
\mathcal P(\rho)
&\le
\mathcal P_{\max}^{\mathrm{sym}}
[\mathbf p(\rho)]+\mathcal A(\rho),
\\
S(\rho)
&\ge
S_{\min}^{\mathrm{sym}}
[\mathbf p(\rho)]-\mathcal A(\rho).
\end{aligned}
\label{eq:arbitrary_state_bounds}
\end{equation}
Asymmetry lets a state exceed the symmetric bounds at fixed
populations, whereas population redistribution moves the bounds
themselves. Because population-conserving extraction can remove $\mathcal A$
without restoring $\mathbf p^0$, a transient symmetry breaking can leave
a lasting change in the reachable limits [Fig.~\ref{fig:symmetry_resource}(c)].

\secpar{Resource required for cooling}Combining
Eq.~\eqref{eq:arbitrary_state_bounds} with
$R_{\mathbf p^0}=\mathcal A+D_{\mathrm{KL}}$ and $\mathcal A\ge0$ shows
that reaching a purity $\mathcal P_{\rm tar}$ requires
$R_{\mathbf p^0}\ge D_{\mathrm{KL}}(\mathbf p\Vert\mathbf p^0)
+\max\{0,\mathcal P_{\rm tar}-\mathcal P_{\max}^{\rm sym}(\mathbf p)\}$,
where $\mathbf p$ is the final population vector; the first term is the
population redistribution and the second the asymmetry that the target
demands (the analogous entropy bound is given in the Supplemental
Material). For cooling to a pure state the minimum is exact,
$\min_{\rho\,\mathrm{pure}}R_{\mathbf p^0}(\rho)=\kappa(\mathbf p^0)
\equiv\min_\lambda\ln(d_\lambda/p_\lambda^0)$, attained by a pure state
inside a single sector that minimizes $d_\lambda/p_\lambda^0$ (proof in
the Supplemental Material).

\begin{figure*}[t]
\centering
\includegraphics[width=\textwidth]{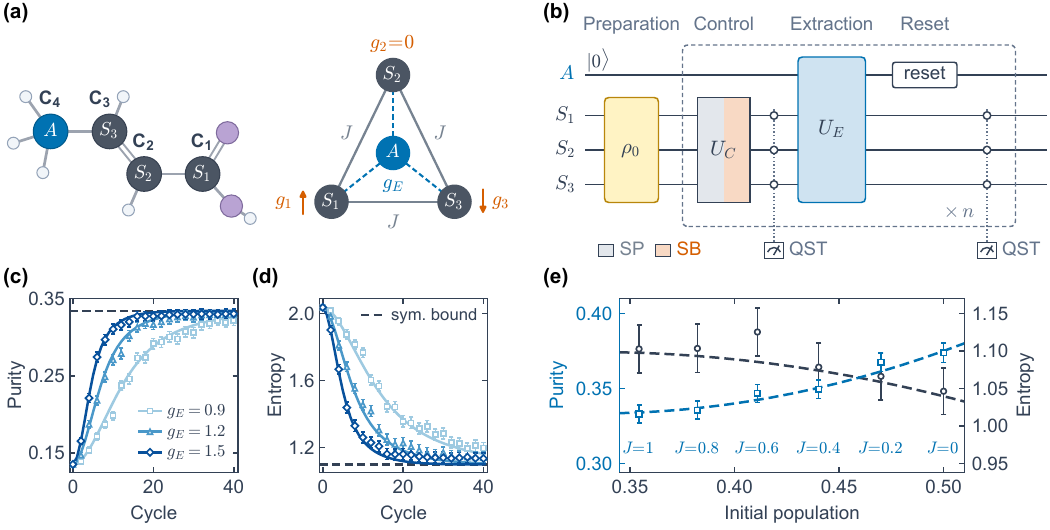}
\caption{Three-spin cooling protocol and the limits of symmetric entropy extraction.
(a) Left: $^{13}$C-labeled trans-crotonic acid. C$_1$--C$_3$ encode the targets
$S_1$--$S_3$, and the methyl carbon C$_4$ (blue) encodes the ancilla $A$.
Right: the model of Eq.~\eqref{eq:model}. The targets interact via the
permutation-symmetric Heisenberg coupling $J$ and couple equally to $A$
($g_E$, dashed lines). Symmetry-preserving (SP) control applies equal
local fields, whereas symmetry-breaking (SB) control uses
$(g_1,g_2,g_3)=(2.7,0,-2.7)$.
(b) The targets are prepared in the Gibbs state $\rho_0=e^{-\beta H_S}/Z$
and undergo $n$ cycles (dashed box). Each cycle consists of control
$U_C$ (SP or SB), extraction $U_E=e^{-iH_Et_E}$, and reset of $A$ to
$|0\rangle$. Open circles mark quantum state tomography (QST) of the
targets after control and extraction.
(c)--(e) Results for extraction alone ($U_C$ omitted) at $\beta=0.1$.
(c),(d) Purity $\mathcal P$ and entropy $S$ (in nats) versus cycle number
$n$ for $J=1$ and $g_E=0.9$, $1.2$, and $1.5$ (light to dark blue).
Solid curves show the theoretical dynamics; dark dashed lines mark the
purity ceiling and entropy floor.
(e) Purity (blue squares, left axis) and entropy (gray circles, right axis)
after 50 cycles at $g_E=1.5$ versus the nominal initial population $p_1^0$,
varied by changing $J$ from 0 to 1 in steps of 0.2. Dashed curves show
the corresponding bounds. Both vertical scales are expanded.
In (c)--(e), open symbols show measurements and error bars denote
$\pm1$ standard deviation from electronic noise; some are smaller than
the symbols.}
\label{fig:setup}
\end{figure*}

\begin{figure*}[tbp]
\centering
\includegraphics[width=0.9\textwidth]{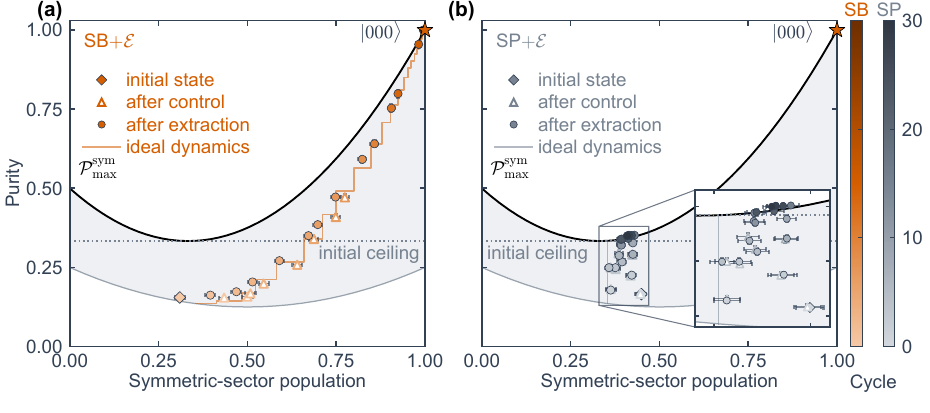}
\caption{Measured trajectories in the $(p_1,\mathcal P)$ plane for
(a) SB$+\mathcal E$ and (b) SP$+\mathcal E$, colored by cycle number $n$
(diamonds: initial state; triangles: after control, first eight cycles;
circles: after extraction), with error bars from the electronic noise.
Thin lines: ideal dynamics with the experimental parameters; shading:
symmetric states, below $\mathcal P_{\max}^{\mathrm{sym}}(p_1)$; dotted:
initial ceiling; star: $|000\rangle$. Inset of (b): enlargement of the SP
data.}
\label{fig:plane}
\end{figure*}

\begin{figure}[tbp]
  \centering
  \includegraphics[width=\columnwidth]{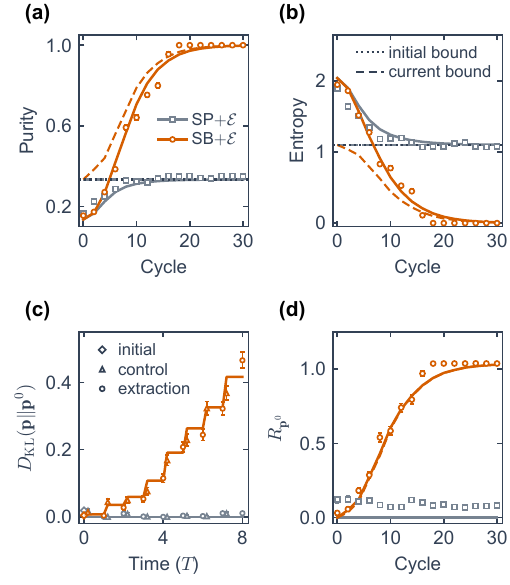}
  \caption{Cooling beyond the initial symmetry bounds (entropy and resource in nats).
Gray and orange: SP- and SB-assisted extraction. Symbols:
tomography data with \(\pm1\) s.d. error bars from the electronic noise (where not visible, they are smaller than the symbols);
curves: theory.
(a),(b) Purity $\mathcal P$ and entropy $S$ versus $n$. Dotted lines:
bounds fixed by the nominal initial populations. Dashed curves:
state-dependent bounds
$\mathcal P_{\max}^{\mathrm{sym}}[\mathbf p(\rho)]+\mathcal A(\rho)$ and
$S_{\min}^{\mathrm{sym}}[\mathbf p(\rho)]-\mathcal A(\rho)$ for the reconstructed
post-extraction states.
(c) $D_{\mathrm{KL}}(\mathbf p\Vert\mathbf p^0)$ during the first eight cycles, with $T$ the duration of one control-and-extraction cycle; diamonds, triangles, and circles: initial state, after control,
after extraction.
(d) $R_{\mathbf p^0}$ after extraction. Solid and dashed curves: theory
and the required lower bound for the purity target.}
\label{fig:SB}
\end{figure}

\secpar{Three-spin model and protocol}We illustrate the bounds with three identical qubits $S_1$--$S_3$ and an
ancilla qubit $A$ [Fig.~\ref{fig:setup}(a)]. The system Hamiltonian, the ancilla coupling, and the
symmetry-preserving (SP) and symmetry-breaking (SB) controls are
\begin{equation}
\begin{aligned}
H_S&=J\sum_{i<j}\left(\sigma_i^x\sigma_j^x+\sigma_i^y\sigma_j^y
+\sigma_i^z\sigma_j^z\right),\\
H_E&=\frac{g_E}{2}\sum_{k=1}^{3}
\left(\sigma_A^+\sigma_k^-+\sigma_A^-\sigma_k^+\right),\\
H_{\mathrm{SP}}&=g_{\mathrm{SP}}\sum_{k=1}^{3}\sigma_k^z,
\qquad
H_{\mathrm{SB}}=\sum_{k=1}^{3}g_k^{\mathrm{SB}}\sigma_k^z,
\end{aligned}
\label{eq:model}
\end{equation}
where $\sigma_k^\alpha$ are Pauli operators,
$\sigma^\pm=(\sigma^x\pm i\sigma^y)/2$, $\hbar=1$, and the
$g_k^{\mathrm{SB}}$ are not all equal.

$H_S$ is an isotropic Heisenberg coupling that is unchanged by any
permutation of the three qubits (the group $S_3$), and the initial state
is its thermal (Gibbs) state $\rho_0=e^{-\beta H_S}/Z$. The three-qubit
space splits into two sectors. The fully symmetric spin-$3/2$ quartet
($d_1=1$) can be purified completely. The two spin-$1/2$ doublets
($d_2=2$) are exchanged by the permutations, so a symmetric state must
weight both copies equally, with no coherence between them. The sector
weights $p_1$ and $p_2=1-p_1$ therefore set the bounds of
Eq.~\eqref{eq:symmetry_bounds}, and the ratio of coupling to
temperature tunes them through $p_1^0=1/(1+e^{6\beta J})$. By the minimum resource above, cooling to a pure state costs at least
$\kappa=\min\{\ln(1/p_1^0),\ln[2/(1-p_1^0)]\}$: for $p_1^0\ge1/3$ the
cheapest target is a pure symmetric state such as $|000\rangle$, and
below this value it is a pure doublet state, which carries asymmetry
$\ln2$.

Entropy is removed by the ancilla, prepared in $|0\rangle_A$ and coupled
equally to the three qubits by the exchange (flip-flop) interaction
$H_E$. Each stroke lets the qubits pass polarization to the ancilla for
a time $t_E$, after which the ancilla is reset; this is the elementary
step of reset-based algorithmic cooling, and we denote its effect on the
qubits by $\mathcal E$. Because all three qubits couple identically,
$\mathcal E$ commutes with every permutation and never moves population
between sectors, whatever the input state
\cite{Shammah2018,Thingna2016,Rao2020}. Repeated extraction therefore
saturates at the bounds fixed by $\rho_0$, however strong the coupling
$g_E$ \cite{Dasari2023,Dasari2022,Navascues2018}.

Between extraction strokes we apply local $z$ rotations. Uniform
rotations ($H_{\mathrm{SP}}$) preserve the symmetry: they leave
both the symmetry and the sector weights unchanged. Unequal rotations
($H_{\mathrm{SB}}$) break it: they tell the qubits
apart, creating asymmetry and moving population between sectors
\cite{Hamma2016,Cavina2024}. $H_S$ only sets
the initial state and is switched off during control and extraction.

We compare three cyclic protocols [Fig.~\ref{fig:setup}(b)]: extraction
alone, SP followed by extraction (SP$+\mathcal E$), and SB followed by extraction
(SB$+\mathcal E$). The first two never leave $\mathcal F_{\mathbf p^0}$ and so
stay below the symmetry limit. SB$+\mathcal E$ can leave it: each control step
reshuffles the sector weights, and the next extraction stroke cools
toward the new, higher limit.

\secpar{Experiment}We implement the protocol on a liquid-state NMR quantum processor, a
Bruker 300~MHz spectrometer at room temperature, using
$^{13}$C-labeled trans-crotonic acid dissolved in d$_6$-acetone
\cite{Baugh2005,Ryan2008}. Its four $^{13}$C nuclear spins form the
register:
C$_1$, C$_2$, C$_3$ are the qubits $S_1$, $S_2$, $S_3$, and the methyl
carbon C$_4$ is the ancilla $A$ [Fig.~\ref{fig:setup}(a)]; the protons are decoupled throughout. The
molecular Hamiltonian and parameters are given in the Supplemental
Material.

Each step consists of preparing the input state from a pseudopure
state \cite{Cory1997,Knill1998}, applying the control and extraction
as optimal-control pulses \cite{Khaneja2005}, and full three-qubit
state tomography \cite{Xin2020,Lu2016}, from which we evaluate
$\mathcal P$, $S$, the sector populations, and $R_{\mathbf p^0}$. In our experiment, the repeated reset of the ancilla is emulated by
repeating single-cycle runs (Supplemental Material): in each run the
targets undergo one cycle with an ancilla in $|0\rangle$ and are then
measured, and in the next run the reconstructed target state is
re-prepared together with a fresh ancilla. Since the reset discards all
target--ancilla correlations, this is equivalent to running the cycles
consecutively. Purity and entropy thus
refer to the effective (deviation) density matrix of the register, as is
standard in NMR quantum information \cite{Knill1998,Lu2016}. Error bars represent the electronic noise of the spectrometer.

\secpar{Limits under symmetric extraction}We first consider extraction without additional control.
Increasing $g_E$ speeds up the approach to the purity ceiling and
entropy floor but leaves these bounds unchanged
[Figs.~\ref{fig:setup}(c) and \ref{fig:setup}(d)].

To change the limits, we instead change the initial populations. Varying $J$ at fixed $\beta$ changes $\rho_0$ without
modifying $\mathcal E$, since $H_S$ is off during extraction; increasing
$p_1^0$ raises the ceiling and lowers the floor, and the finite-cycle
data follow these bounds [Fig.~\ref{fig:setup}(e)].

\secpar{Cooling beyond the initial bounds}Figure~\ref{fig:plane} places the
reconstructed states in the $(p_1,\mathcal P)$ plane. For the same nominal
initial state, SB$+\mathcal E$ follows the ideal staircase: control steps
raise $p_1$, extraction raises the purity, and the states climb along the
symmetric boundary toward $|000\rangle$, far above the initial ceiling.
SP$+\mathcal E$ stays near the initial population and saturates at the
ceiling; its late states lie slightly above
$\mathcal P_{\max}^{\mathrm{sym}}(p_1)$, as
Eq.~\eqref{eq:arbitrary_state_bounds} allows for their small residual
asymmetry. Accordingly, the SB states rise above the initial purity
ceiling and fall below the entropy floor, whereas the SP states remain
near the plateau [Figs.~\ref{fig:SB}(a) and \ref{fig:SB}(b)].

The sector populations reveal the mechanism [Fig.~\ref{fig:SB}(c)]. In
theory, $D_{\mathrm{KL}}(\mathbf p\Vert\mathbf p^0)$ grows during each
SB control step and stays constant during extraction, while it vanishes
for SP; the data show substantial redistribution under SB and much
smaller changes under SP. Correspondingly, the SB states acquire much
more resource [Fig.~\ref{fig:SB}(d)]. At late cycles the theoretical
$R_{\mathbf p^0}$ approaches its population contribution: the resource
persists mainly as redistributed sector weights even when asymmetry is
small, so cooling beyond the initial bounds does not require
persistent asymmetry.
The ideal SB trajectory ends at $|000\rangle$, whose resource
$\ln(1/p_1^0)=\kappa\simeq1.04$~nats is entirely population
redistribution, the minimum possible.

\secpar{Discussion}Symmetric extraction only accelerates the approach
to the symmetry limits; exceeding them requires the resource
$R_{\mathbf p^0}$.

In the three-spin experiment, symmetry-breaking control supplies this
resource and outperforms symmetry-preserving control, and population
redistribution retains the benefit after the asymmetry has diminished. The accessible state structure
is therefore a control target alongside extraction strength.
For $N$ initially maximally mixed permutation-symmetric qubits,
$\kappa=N\ln2-\ln(N+1)$: cooling to a pure state requires an extensive
resource, whereas entropy removal without it is at most $\ln(N+1)$. Inserting brief symmetry-breaking pulses into
reset-based cooling is therefore a simple route to colder registers on
quantum processors and simulators with symmetric couplings.

\secpar{Acknowledgement}We acknowledge support from the National Natural Science Foundation of
China (Grant Nos.~12574543 and 12575020), the Guangdong Provincial
Quantum Science Strategic Initiative (GDZX2203001, GDZX2303001,
GDZX2403004, GDZX2503001, and GDZX2506002), the Guangdong Basic and
Applied Basic Research Foundation (2025A1515011599 and 2026B1515020012),
and the Shenzhen Science and Technology Program
(QNXMC20250701094705008).

\bibliographystyle{apsrev4-2}
\bibliography{ref}

\end{document}